\documentclass[journal]{IEEEtran}

\usepackage[pdftex]{graphicx}
\graphicspath{{figures/}{pdf/}}
\DeclareGraphicsExtensions{.pdf,.png,.jpg}
\usepackage[cmex10]{amsmath}
\usepackage{amssymb}
\usepackage{array}
\usepackage{url}
\usepackage{algorithm}
\usepackage{algorithmic}
\usepackage{hyperref}
\hypersetup{hidelinks}

\begin{document}

\title{Overhead-Aware Multilayer Graph Learning for Network-Managed Multi-Attack Detection in RPL-Based Low-Power IoT Networks}

\author{
Sohail~Abbas,~\IEEEmembership{ Senior Member,~IEEE,} 
Muhammad~Kazim,~\thanks{Corresponding author: M. Kazim (e-mail: muhammad.kazim@ndsu.edu).}%
Muhammad~Fayaz,~\IEEEmembership{Member,~IEEE,} 
and~Harun~Pirim%
\thanks{M. Kazim and H. Pirim are with the Department of Industrial and Manufacturing Systems Engineering, North Dakota State University, Fargo, ND, United States.}%
\thanks{S. Abbas is with the Department of Computer Science, College of Computing and Informatics, University of Sharjah, Sharjah, United Arab Emirates.}%
\thanks{M. Fayaz is with the Department of Computer Science and IT, University of Malakand, Chakdara 18800, Pakistan.}}
  
\markboth{IEEE Transactions on Network and Service Management,~Vol.~XX, No.~XX, 2026}
{Abbas \MakeLowercase{\textit{et al.}}: Multilayer Graph Learning for Network-Managed RPL Attack Detection}

\maketitle

\begin{abstract}
The routing protocol for low-power and lossy networks (RPL) is a core protocol for resource-constrained Internet of Things (IoT) deployments, but its control-plane and rank-based routing logic remain vulnerable to topology manipulation, flooding, and version-number disruption. For network management, the challenge is not only to detect compromised motes but also to understand which routing, control, and delivery signals reveal the impact of an attack without imposing computation overhead on constrained devices. Most learning-based RPL intrusion detection systems represent each node or traffic window as an independent feature vector, which weakens their ability to capture how attacks propagate through routing structure, link quality, temporal behavior, and anomaly relationships. This paper proposes an overhead-aware multilayer graph learning framework for root/controller-side node-level detection across multiple RPL attack families. Each Cooja/Contiki-NG snapshot is represented as a four-layer graph containing routing, link-quality, temporal-behavior, and trust/anomaly relations. The proposed Attn-ML-GCN learns layer-specific node embeddings and adaptively fuses them for attack-participating node detection. The framework is evaluated against classical flat-feature baselines, gradient-boosted tree models, an MLP, Q-network-style neural baselines, a collapsed aggregate-graph GCN, and a fixed-fusion multilayer GCN. In the Cooja multi-attack benchmark, Attn-ML-GCN achieves 84.2\% balanced accuracy and 70.3\% F1-score, improving over the strongest flat-feature baseline by 8.4 and 9.1 percentage points, respectively. Overhead analysis shows that DODAG Information Solicitation (DIS) flooding increases control-message volume by 116.3\% and transmission volume by 16.5\% relative to normal RPL, while version-number attacks sharply reduce PDR. The results indicate that preserving RPL relation layers improves attack detection while supporting interpretable and overhead-aware network management, directly addressing the observed overhead impacts.
\end{abstract}

\begin{IEEEkeywords}
Internet of Things, RPL, low-power and lossy networks, network management, routing attacks, multilayer networks, graph neural networks, attention, intrusion detection.
\end{IEEEkeywords}

\IEEEpeerreviewmaketitle

\section{Introduction}

\IEEEPARstart{T}{he} Internet of Things (IoT) increasingly supports sensing, actuation, and autonomous control in environments where devices are inexpensive, battery-powered, and deployed over unreliable wireless links. Smart buildings, industrial monitoring, precision agriculture, healthcare telemetry, and urban sensing systems often rely on low-power and lossy networks (LLNs), where nodes must communicate despite limited energy, memory, processing capability, and link stability. In such networks, routing security is a network-management problem as much as a classification problem. A routing attack can increase retransmissions, drain batteries, isolate subtrees, delay critical telemetry, and reduce trust in the deployed monitoring service.

The routing protocol for low-power and lossy networks (RPL) is the standard IPv6 routing protocol for LLNs \cite{winter2012rpl}. RPL organizes nodes into a destination-oriented directed acyclic graph (DODAG) rooted at a sink or border router. Each node selects a preferred parent according to advertised rank and link-quality information, allowing traffic to flow upward toward the root. This design is efficient for constrained devices, but it exposes the network to several control-plane and topology-manipulation attacks. In a decreased-rank attack (DRA), a malicious node advertises an artificially attractive rank to become a preferred parent. In a DIS-flooding attack, an attacker repeatedly transmits solicitation messages, increasing control-plane activity and energy consumption. In a version-number attack, a malicious node triggers unnecessary DODAG repairs by manipulating the RPL version field. These attacks differ in mechanism, but they share a common property: their impact is expressed through the network structure, not only through isolated node attributes \cite{wallgren2013routing,alfriehat2024rpl}.

Learning-based intrusion detection has an attractive direction for RPL security. Classical machine learning, deep neural networks, and reinforcement-learning-inspired models can learn nonlinear relationships among rank, received signal strength indicator (RSSI), parent metric, delay, packet-delivery ratio (PDR), and control-message behavior \cite{yavuz2018deep,ghaleb2024ml}. However, many existing pipelines still represent each node or observation window as a flat feature vector. This representation is useful, but incomplete. A node's rank is meaningful only relative to its parent and neighbors; a control-message burst is more suspicious when viewed with routing context; and packet-delivery degradation can be local, propagated, or attack-induced depending on the surrounding topology. A flat-feature detector can learn from the values assigned to a node, but it does not directly model which nodes are connected, which nodes share link-quality behavior, or how suspicious patterns spread through the DODAG.

Graph neural networks (GNNs) provide a natural alternative because RPL is itself a graph protocol. A graph-based detector can combine node features with local topology, allowing detection to depend on both what a node reports and how that node is embedded in the routing structure. Recent studies have shown growing interest in GNN-based intrusion detection for IoT and network-security applications \cite{bilot2023gnnids,zhong2024gnnids,dong2023gnniot}. RPL-oriented graph learning has also begun to appear, including GCN-based intrusion detection over routing-attack datasets \cite{shivananjappa2024rplgnn}. However, existing approaches often rely on simple, static graph representations, which present several drawbacks for multi-attack detection. Specifically, collapsing heterogeneous interactions into a single edge set results in significant information loss, as the distinct semantic nuances of routing parenthood, link quality, and temporal behavior are discarded. Furthermore, static graphs are unable to isolate the propagation of attack effects across different logical planes, often leading to a "smoothing" effect where subtle anomalies are masked by dominant normal traffic patterns. These limitations suggest that a single-layer abstraction is a simplification that fails to capture the multi-faceted nature of RPL behavior, where different relations—routing parenthood, link quality, temporal behavior, and anomaly similarity—encode distinct, non-overlapping views of the same LLN.

Multilayer network theory provides the missing representation. Instead of collapsing all interactions into one graph, a multilayer network preserves distinct relation types over the same physical nodes \cite{kivela2014multilayer,boccaletti2014structure}. This is important because aggregation can create artificial paths, hide relation-specific structure, and blur the mechanism through which an attack manifests \cite{wehmuth2021spurious}. The value of multilayer modeling has been demonstrated in infrastructure domains where failure and vulnerability emerge from coupled systems rather than isolated components. For example, multilayer analysis of coupled electricity and gas networks reveals critical nodes and robustness patterns that are not visible in single-layer abstractions \cite{kazim2024multilayer}. Attention-based multilayer GNNs have also been used for predictive maintenance and risk clustering in power-grid infrastructure by fusing spatial, temporal, and causal relations \cite{kazim2025multilayergnn}. The present work transfers this modeling principle to RPL security: when attack behavior emerges through multiple interacting relations, those relations should be modeled explicitly rather than collapsed prematurely.

This paper proposes an overhead-aware multilayer graph learning framework for root/controller-side binary node-level detection across multiple RPL attack families. Each Cooja/Contiki-NG snapshot is represented as a four-layer graph over the same physical nodes. The routing layer preserves DODAG parent-child structure and rank-based reachability. The link-quality layer captures parent-metric and wireless-quality consistency. The temporal layer represents similarity in time-window behavior such as delay, PDR, and packet activity. The trust/anomaly layer captures suspicious deviation patterns without using direct attack-audit fields as model inputs. A layer-specific GCN branch learns node embeddings from each relation, and the proposed Attn-ML-GCN uses cross-layer attention to fuse the embeddings for attack-participating node detection.

The study is designed to address four limitations that commonly weaken RPL intrusion-detection papers. First, it evaluates multiple attack mechanisms rather than only one routing attack. The Cooja benchmark includes DRA, DIS flooding, and version-number attacks, and external validation uses the publicly available RPL-IDS Behavior Dataset, which contains normal traffic and RPL attack traces including decreased-rank, DIS flooding, version-number, and selective-forwarding attacks~\cite{hunsr2026rplidsdataset}. Second, it compares graph learning with strong flat-feature baselines, including logistic regression, random forest, XGBoost, LightGBM, an MLP, and Q-network-style neural baselines. Third, it separates the value of graph structure from the value of multilayer structure by comparing a collapsed aggregate-graph GCN (Agg-GCN), a fixed-fusion multilayer GCN (ML-GCN), and the attention-weighted Attn-ML-GCN. Fourth, it reports operational overhead using normal no-attack baselines at 50, 100, and 150 nodes, allowing attack impact to be interpreted in terms of PDR, communication volume, control packets, and radio/CPU tick proxies.

The central research question is:
\begin{quote}
\textit{Can routing, link-quality, temporal-behavior, and trust/anomaly relations be jointly modeled as a multilayer graph to improve root/controller-side RPL attack detection while preserving interpretability and operational overhead awareness?}
\end{quote}
To answer this question, all models are trained and evaluated using the same parsed observations, labels, and split protocols. Graph models receive relation-specific adjacency matrices in addition to node features, while flat-feature baselines receive the same node features without adjacency information. This controlled design makes it possible to attribute performance differences to representation and model architecture rather than to inconsistent data exposure.

The main contributions of this paper are summarized as follows.
\begin{itemize}
    \item We formulate RPL intrusion detection as a four-layer graph learning problem that explicitly represents routing, link-quality, temporal behavior, and trust/anomaly relations over the same LLN nodes.
    \item We develop Attn-ML-GCN, an attention-weighted multilayer GCN that learns layer-specific node embeddings and adaptively fuses them for binary attack-node detection across multiple RPL attack families.
    \item We construct a multi-attack Cooja/Contiki-NG benchmark covering DRA, DIS flooding, and version-number attacks, together with no-attack baselines at 50, 100, and 150 nodes for overhead and scalability analysis.
    \item We benchmark the proposed model against multiple non-graph and graph baselines, including logistic regression, random forest, XGBoost, LightGBM, MLP, Q-network-style neural models, a collapsed aggregate-graph GCN, and a fixed-fusion multilayer GCN under controlled training and held-out evaluation.
    \item We provide external run-held-out validation on a public RPL-IDS behavior dataset to assess whether the learned detection behavior transfers beyond the in-house Cooja traces.
    \item We analyze attack overhead, layer contribution, aggregation effects, and propagation depth to clarify when multilayer graph structure helps and how different attack types stress the RPL network.
\end{itemize}

The remainder of this paper is organized as follows. Section~II reviews related work on RPL security, learning-based intrusion detection, and multilayer graph learning. Section~III presents the mathematical preliminaries and problem formulation. Section~IV describes the proposed multilayer graph methodology. Section~V presents the experimental design, baselines, datasets, metrics, and overhead protocol. Section~VI reports and discusses the detection, external validation, ablation, and overhead results. Section~VII concludes the paper and outlines limitations and future work.

\section{Related Work}
\label{sec:related_work}

This section reviews RPL security, learning-based intrusion detection, graph-based IDS methods, and multilayer graph learning. In contrast to existing surveys, we focus specifically on binary attack-node detection across multiple RPL attack families with a mathematically explicit multilayer structure, external validation, and overhead-aware evaluation.

RPL security has been studied from both protocol and detection perspectives. Rank, version-
number, sinkhole, blackhole, grayhole, and flooding attacks severely degrade routing quality,
resource availability, and control-plane stability \cite{wallgren2013routing,ribera2022rplids,alfriehat2024rpl}. Protocol-level defenses such as SVELTE, SecRPL, and VeRA monitor RPL behavior or protect rank/version information using lightweight security mechanisms \cite{raza2013svelte,deebak2020secrpl,tsoukaneri2020vera}. While valuable, these static protocol-level defenses are fundamentally blind to insider threats from legitimately authenticated but compromised nodes. Furthermore, they fail to distinguish benign routing instability such as natural link degradation or misconfiguration from active malicious anomalies, thereby underscoring the critical necessity for adaptive, controller-side learning-based intrusion detection systems (IDS).

Learning-based RPL IDS methods commonly convert node-window observations into flat feature vectors containing rank, RSSI, parent metric, delay, packet delivery, and control-message statistics. Deep feed-forward models have detected decreased-rank, hello-flood, and version-number attacks \cite{yavuz2018deep}, while attacker position can influence detection performance \cite{ghaleb2024ml}. DQN, DDQN, and dueling DDQN models provide nonlinear neural baselines \cite{mnih2015human,vanhasselt2016deep,wang2016dueling}.Crucially, these flat-
feature formulations suffer from "spatial blindness": they treat network nodes as statistically independent entities. By ignoring the parent-child topology, local neighborhoods, and relation-specific structures inherent in RPL's Destination-Oriented Directed Acyclic Graphs (DODAGs), flat-feature models fail to detect highly coordinated or topologically distributed
routing attacks.

Graph learning addresses this limitation because communication events, hosts, flows, and IoT devices are naturally relational \cite{bilot2023gnnids,zhong2024gnnids,dong2023gnniot}. Multigraph and GNN models have been used for IoT intrusion detection \cite{altaf2023multigraph}, and GCN-based models have been evaluated for RPL routing-attack detection \cite{shivananjappa2024rplgnn}. However, existing graph-based RPL IDS methods are severely bottlenecked by their reliance on a single, homogeneous graph support. Collapsing fundamentally different interaction types (e.g., control-plane parental links, physical link quality, and temporal
communication patterns) into a single adjacency matrix creates spurious paths and strips away the unique behavioral signatures of distinct attack vectors, ultimately degrading detection accuracy \cite{kivela2014multilayer,boccaletti2014structure,wehmuth2021spurious}.

Multilayer GNNs combine relation-specific propagation with cross-layer fusion. Prior studies have used multilayer graph convolution, node replicas, supra-adjacency representations, and multi-view attention for classification and anomaly tasks \cite{ghorbani2018mgcn,zangari2021graph,grassia2021mgnn,zhang2023mvma,zhang2023flexible,zandi2025attention}. Multilayer modeling has also revealed hidden vulnerability patterns in infrastructure systems and power-grid learning tasks \cite{kazim2024multilayer,kazim2025multilayergnn}.  Despite these theoretical advancements, multilayer GNNs have not yet been
adapted to the unique, resource-constrained environments of Low-power and Lossy Networks
(LLNs). Specifically, there remains a critical gap in the literature for an overhead-aware RPL IDS that can: (1) preserve distinct routing, link-quality, and temporal relationships without information loss,
(2) provide a rigorous comparison against both flat and aggregated-graph
baselines,
(3) demonstrate robustness across diverse attack families, and (4) explicitly quantify controller computational overhead relative to normal network operations.

\begin{table*}[t]
\centering
\caption{Comparison of the Proposed Attn-ML-GCN with Existing RPL Intrusion Detection Literature.}
\label{tab:comparison}
\renewcommand{\arraystretch}{1.3}
\resizebox{\textwidth}{!}{
\begin{tabular}{lcccccc}
\hline
\textbf{Study} & \textbf{Core Methodology} & \textbf{Network Representation} & \textbf{Relation-Preserving} & \textbf{Multi-Attack Scope} & \textbf{External Validation} & \textbf{Overhead Analysis} \\ \hline
Raza et al. \cite{raza2013svelte} & Rule-based/SVELTE & Static Topology & No & No & No & Partial \\
Yavuz et al. \cite{yavuz2018deep} & Deep Feed-forward & Flat Feature Vector & No & Yes & No & No \\
Ghaleb et al. \cite{ghaleb2024ml} & Random Forest/SVM & Flat Feature Vector & No & No & No & No \\
Shivananjappa et al. \cite{shivananjappa2024rplgnn} & GCN & Homogeneous Graph & No & Yes & No & No \\
Altaf et al. \cite{altaf2023multigraph} & Multigraph GNN & Multigraph & Partial & No & No & No \\
\textbf{This Work} & \textbf{Attn-ML-GCN} & \textbf{Multilayer Graph} & \textbf{Yes} & \textbf{Yes} & \textbf{Yes} & \textbf{Yes} \\ \hline
\end{tabular}
}
\end{table*}

\section{Preliminaries and Problem Formulation}
\label{sec:preliminaries}

This section defines the mathematical objects needed for the proposed framework. Detailed baseline model equations and hyperparameter ranges are provided in the released repository; the main paper focuses on the RPL attack model and the multilayer graph formulation.

\subsection{RPL Routing and Attack Perturbations}

Let $G_t=(V,E_t)$ denote an RPL routing graph at observation window $t$, where $V=\{v_0,\ldots,v_{N-1}\}$ is the set of motes and $v_0$ is the root. Each node $v_i$ maintains a rank $R_i(t)$ and selects a preferred parent $p_i(t)$ from a neighbor set $\mathcal{N}_i(t)$. In simplified form, parent selection can be written as
\begin{equation}
p_i(t)=\arg\min_{v_j\in\mathcal{N}_i(t)}
\Psi\left(R_j^{adv}(t),Q_{ij}(t),C_j(t)\right),
\label{eq:bg_parent_selection}
\end{equation}
where $R_j^{adv}(t)$ is the advertised rank of neighbor $v_j$, $Q_{ij}(t)$ is link-quality evidence, and $C_j(t)$ represents additional objective-function cost.

RPL attacks perturb the quantities used in \eqref{eq:bg_parent_selection}. In a decreased-rank attack,
\begin{equation}
R_j^{adv}(t)=R_j(t)-\delta_j(t), \qquad \delta_j(t)>0,
\label{eq:bg_dra}
\end{equation}
which makes the malicious node appear closer to the root. In a DIS-flooding attack, the attacker increases the solicitation rate
\begin{equation}
\rho_j^{DIS}(t)=\frac{N_j^{DIS}(t)}{\Delta t},
\label{eq:bg_dis_rate}
\end{equation}
where $N_j^{DIS}(t)$ is the number of DIS messages transmitted during window $\Delta t$. In a version-number attack, the adversary perturbs the DODAG version state:
\begin{equation}
V_j^{adv}(t)=V(t)+\eta_j(t), \qquad \eta_j(t)>0.
\label{eq:bg_version}
\end{equation}
These perturbations differ in mechanism, but all can alter routing dynamics, control overhead, or packet-delivery behavior.

\subsection{Flat, Graph, and Multilayer Detection}

In flat-feature IDS, each node-window observation is represented as $x_i(t)\in\mathbb{R}^{F}$ and classified independently as $\hat{y}_i(t)=f_\theta(x_i(t))$. This formulation is useful for classical, boosted-tree, MLP, and Q-network-style baselines, but the prediction depends on the node feature vector rather than the RPL neighborhood. A graph detector instead predicts
\begin{equation}
\hat{Y}_t=f_{\Theta}(X_t,A_t),
\label{eq:bg_graph_classifier}
\end{equation}
where $X_t\in\mathbb{R}^{N\times F}$ and $A_t$ encodes the snapshot topology. A one-layer GCN propagation can be written as
\begin{equation}
H^{(k+1)}=
\phi\left(\hat{D}^{-\frac{1}{2}}\hat{A}
\hat{D}^{-\frac{1}{2}}H^{(k)}W^{(k)}\right),
\label{eq:bg_gcn}
\end{equation}
where $\hat{A}=A+I$ and $\hat{D}_{ii}=\sum_j\hat{A}_{ij}$ \cite{kipf2017semi}.

A multilayer graph represents several relation types over the same physical nodes:
\begin{equation}
\mathcal{M}_t=(V,\mathcal{L},\{E_t^{(\ell)}\}_{\ell\in\mathcal{L}},X_t),
\label{eq:bg_multilayer}
\end{equation}
where $\mathcal{L}$ is the set of routing, link-quality, temporal, and trust/anomaly layers.

A collapsed aggregate graph can be formed as
\begin{equation}
A^{agg}=\sum_{\ell\in\mathcal{L}}\omega_{\ell}A^{(\ell)}, \qquad
\sum_{\ell\in\mathcal{L}}\omega_{\ell}=1.
\label{eq:bg_aggregation}
\end{equation}
This many-to-one mapping can create spurious paths and remove relation identity. The benchmark therefore compares Agg-GCN with layer-preserving ML-GCN and Attn-ML-GCN.

\subsection{Layer-Specific Propagation and Fusion}

Multilayer GNNs preserve relation identity by applying layer-specific propagation:
\begin{equation}
H_{\ell}^{(k+1)}=
\phi\left(\hat{A}^{(\ell)}H_{\ell}^{(k)}W_{\ell}^{(k)}\right),
\qquad \ell\in\mathcal{L},
\label{eq:bg_layer_gcn}
\end{equation}
Attention fusion assigns a score and normalized weight to each relation layer:
\begin{equation}
s_{\ell}=g_{\psi}\left(H_{\ell}^{(K)}\right),\qquad
\alpha_{\ell}=
\frac{\exp(s_{\ell})}{\sum_{m\in\mathcal{L}}\exp(s_m)}.
\label{eq:bg_layer_attention}
\end{equation}
The fused node representation is
\begin{equation}
Z_i=
\big\Vert_{\ell\in\mathcal{L}}
\alpha_{\ell}h_{i,\ell}^{(K)},
\label{eq:bg_attn_fusion}
\end{equation}
where $\Vert$ denotes concatenation. The proposed model instantiates \eqref{eq:bg_layer_gcn}--\eqref{eq:bg_attn_fusion} for routing, link-quality, temporal-behavior, and trust/anomaly layers.

\section{Methodology}
\label{sec:methodology}

\begin{figure}[!t]
\centering
\includegraphics[width=0.8\columnwidth]{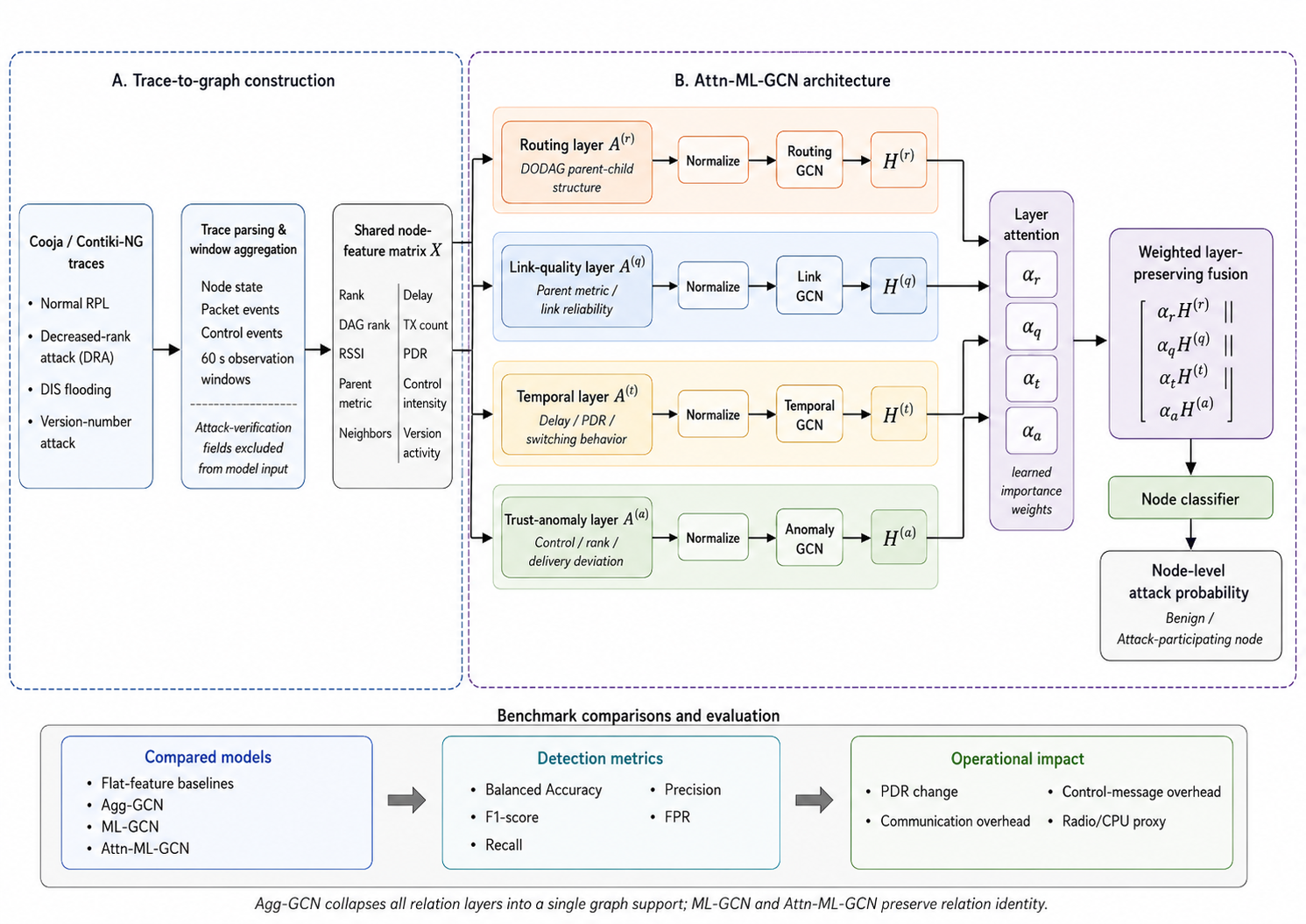}
\caption{Proposed multilayer graph learning architecture. Each snapshot is represented by a node-feature matrix and four relation-specific adjacency matrices. Layer-specific graph convolutions encode routing, link-quality, temporal, and anomaly evidence; ML-GCN fuses these embeddings with fixed concatenation, while Attn-ML-GCN learns cross-layer attention weights.}
\label{fig:model_architecture}
\end{figure}

This section describes the trace-driven methodology used to build the proposed multilayer graph learning framework for binary attack-node detection in RPL networks. The method starts from Cooja/Contiki-NG logs and external RPL behavior traces rather than from a purely synthetic feature generator. All models use the same parsed node observations. Flat-feature baselines receive only the node-feature matrix, whereas graph-based models additionally receive relation-specific adjacency matrices that encode routing, link-quality, temporal, and anomaly structure. Fig.~\ref{fig:model_architecture} gives the proposed Attn-ML-GCN architecture, and Algorithm~\ref{alg:trace_driven_ml_gcn} summarizes the complete trace-to-evaluation pipeline. This design isolates the effect of explicit network information while keeping the data source, labels, and train/test split identical across model families.

\begin{algorithm}[!t]
\caption{Trace-Driven Attn-ML-GCN Pipeline}
\label{alg:trace_driven_ml_gcn}
\scriptsize
\begin{algorithmic}[1]
\REQUIRE Logs $\mathcal{C}$, layers $\mathcal{L}=\{r,q,t,a\}$, splits $\mathcal{S}_{tr},\mathcal{S}_{val},\mathcal{S}_{te}$
\ENSURE Parameters $\Theta^\star$, threshold $\tau^\star$, metrics $\mathcal{M}_{te}$
\STATE $\mathcal{D}\leftarrow\emptyset$
\FORALL{$c\in\mathcal{C}$}
    \STATE $(\mathcal{T}_c,\mathcal{P}_c,\mathcal{U}_c,\mathcal{V}_c)\leftarrow \mathrm{Parse}(c)$
    \FORALL{$s\in\mathrm{Window}(\mathcal{T}_c,\Delta t)$}
        \STATE $X_s\leftarrow f_x(\mathcal{T}_c,\mathcal{P}_c,\mathcal{U}_c,s)$;\quad $Y_s\leftarrow f_y(\mathcal{V}_c,s)$
        \FORALL{$\ell\in\mathcal{L}$}
            \STATE $A_s^{(\ell)}\leftarrow f_\ell(X_s,\mathcal{T}_c,\mathcal{P}_c,\mathcal{U}_c)$
            \STATE $\tilde A_s^{(\ell)}\leftarrow A_s^{(\ell)}+I$;\quad $\hat A_s^{(\ell)}\leftarrow(\tilde D_s^{(\ell)})^{-1/2}\tilde A_s^{(\ell)}(\tilde D_s^{(\ell)})^{-1/2}$
            \STATE $H_{s,\ell}\leftarrow \phi(\hat A_s^{(\ell)}X_sW^{(\ell)})$
        \ENDFOR
        \STATE $\alpha_\ell\leftarrow \mathrm{softmax}_{\ell\in\mathcal{L}}(g_\psi(H_{s,\ell}))$
        \STATE $Z_s\leftarrow \rho\!\left(\big\Vert_{\ell\in\mathcal{L}}\alpha_\ell H_{s,\ell}\right)$
        \STATE $\mathcal{D}\leftarrow\mathcal{D}\cup\{(X_s,\{\hat A_s^{(\ell)}\}_{\ell\in\mathcal{L}},Y_s,Z_s)\}$
    \ENDFOR
\ENDFOR
\STATE $\Theta^\star\leftarrow\arg\min_{\Theta}\sum_{s\in\mathcal{S}_{tr}}\mathcal{L}_{ce}(Y_s,Z_s;\Theta)$
\STATE $\tau^\star\leftarrow\arg\max_{\tau}\mathrm{F1}(\mathcal{S}_{val};\Theta^\star,\tau)$
\STATE $\mathcal{M}_{te}\leftarrow\mathrm{Eval}(\mathcal{S}_{te};\Theta^\star,\tau^\star)$
\RETURN $\Theta^\star,\tau^\star,\mathcal{M}_{te}$
\end{algorithmic}
\end{algorithm}

\subsection{Cooja Trace Generation and Parsing}

\begin{figure}[!t]
\centering
\includegraphics[width=0.7\columnwidth]{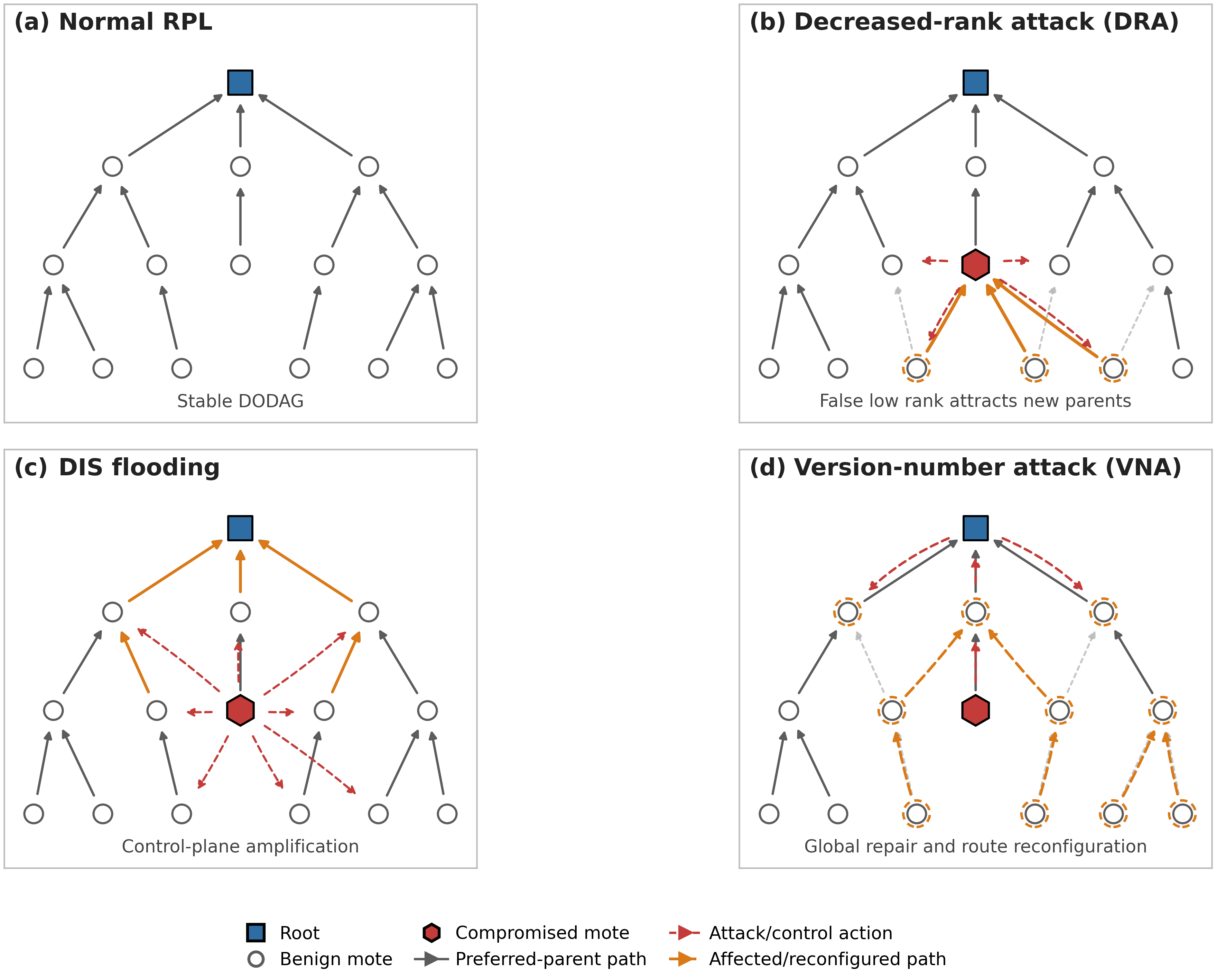}
\caption{RRPL attack scenarios and observable network-management signals. DRA manipulates parent selection, DIS flooding overloads the control plane, and version-number attacks trigger unnecessary repairs. The root/controller detects these attacks using routing, packet, control, timing, and anomaly features.}
\label{fig:attack_scenarios}
\end{figure}

The Cooja/Contiki-NG environment consists of one RPL root and a configurable number of non-root motes. The main attack benchmark uses 50-node networks with compromised-node ratios of 10\%, 20\%, and 30\%, while the no-attack overhead baseline is repeated at 50, 100, and 150 nodes for scalability analysis. Three RPL attack families are implemented: decreased rank attack, DIS flooding, and version-number attack. As summarized in Fig.~\ref{fig:attack_scenarios}, DRA manipulates the rank advertised in DIO messages, DIS flooding increases control-plane solicitation activity, and version-number attack triggers unnecessary DODAG repair behavior. Each run produces serial logs containing periodic node observations, packet transmission and reception events, control-message statistics, and attack-verification records.

A parser converts each log into structured tables. Periodic \texttt{TRACE} records provide node state, including rank, DAG rank, preferred parent, parent metric, RSSI, neighbor count, role, and scenario label. Packet records provide transmission count, reception count, delay, and PDR. Control records provide DIO, DIS, DAO, and version-update activity when available. The parser aggregates these records into fixed-width observation windows of length $\Delta t$, producing one graph snapshot per scenario and time bucket. Attack-verification fields are kept separate: they confirm that the simulated attack executed correctly, but they are deliberately excluded from the model feature matrix and graph-construction functions.

\subsection{Threat Model}

The adversary controls a subset $\mathcal{M}\subset V\setminus\{v_0\}$ of non-root motes. A malicious mote can manipulate advertised rank, transmit excessive DIS control messages, or trigger illegitimate version updates, but it cannot compromise the root, modify the trace parser, alter the ground-truth scenario labels, or directly change observations generated by benign motes. The detector is assumed to run at the root or at an external controller after telemetry has been collected. This placement is consistent with constrained LLNs because motes are not required to execute the graph model locally.

The attack set is expressed through observable deviations in RPL state and traffic behavior. For DRA, a malicious node advertises
\begin{equation}
R_i^{adv}=\max(R_{\min},R_i-\delta_i), \qquad i\in\mathcal{M}, \ \delta_i>0,
\label{eq:dra_rank}
\end{equation}
which can make it appear more attractive during parent selection. For DIS flooding, the solicitation rate $\rho_i^{DIS}$ of a compromised mote exceeds its normal baseline; for version-number attack, the observed version increment $\Delta V_i$ becomes inconsistent with normal global repair behavior. The detector does not observe the attack action variables directly. It receives only passive routing, link, packet, control, and temporal features.

The learning task is node-level binary intrusion detection:
\begin{equation}
f_\Theta\!\left(X,\{A^{(\ell)}\}_{\ell\in\mathcal{L}}\right)_i
\rightarrow \Pr(y_i=1),
\label{eq:intrusion_detection_objective}
\end{equation}
where $y_i=1$ denotes a compromised or attack-participating mote and $\mathcal{L}=\{r,q,t,a\}$ is the set of relation layers.

\subsection{Problem Setting and Notation}

Let an RPL network contain $N$ nodes, where $v_0$ denotes the root and $V=\{v_0,\ldots,v_{N-1}\}$ denotes the set of participating nodes including benign and potentially malicious nodes. At each observation window, the network is represented as a multilayer graph
\begin{equation}
\mathcal{G}=\left(V,\mathcal{E},X,Y\right), \qquad
\mathcal{E}=\left\{E^{(r)},E^{(q)},E^{(t)},E^{(a)}\right\},
\label{eq:multilayer_graph}
\end{equation}
where $E^{(r)}$, $E^{(q)}$, $E^{(t)}$, and $E^{(a)}$ are the routing, link-quality, temporal-behavior, and trust/anomaly edge sets, respectively. The node-feature matrix is $X\in\mathbb{R}^{N\times F}$, and the label vector is $Y\in\{0,1\}^{N}$, where $y_i=0$ indicates a benign node and $y_i=1$ indicates a malicious or attack-participating node.

Following multilayer GNN notation, each physical node can also be viewed as a set of layer replicas $(v_i,\ell)$, one replica per relation layer. The corresponding conceptual supra-adjacency is
\begin{equation}
\mathcal{A}_{\mathrm{sup}}=
\begin{bmatrix}
A^{(r)} & \lambda I & \lambda I & \lambda I\\
\lambda I & A^{(q)} & \lambda I & \lambda I\\
\lambda I & \lambda I & A^{(t)} & \lambda I\\
\lambda I & \lambda I & \lambda I & A^{(a)}
\end{bmatrix},
\label{eq:supra_adj}
\end{equation}
where diagonal blocks encode intra-layer RPL relations and off-diagonal identity blocks encode same-node cross-layer coupling. The implementation does not materialize $\mathcal{A}_{\mathrm{sup}}$ as a single large graph. Instead, it uses the equivalent controlled design in Fig.~\ref{fig:model_architecture}: relation-specific graph convolutions process the diagonal blocks, and cross-layer coupling is performed by the fusion operation over node replicas. This keeps the method transparent and makes ablation of individual RPL relation layers straightforward.

For comparison, the aggregate graph baseline collapses the normalized layer supports into a single graph:
\begin{equation}
\hat{A}^{(agg)}=\frac{1}{|\mathcal{L}|}
\sum_{\ell\in\mathcal{L}}\hat{A}^{(\ell)}.
\label{eq:aggregate_adj}
\end{equation}
This baseline uses graph connectivity but discards relation identity. It therefore tests whether the proposed multilayer representation is useful beyond simply giving a GCN access to more edges.

For node $v_i$ in snapshot $s$, the feature vector is constructed from passive node and packet observations:
\begin{equation}
x_i=\left[
\tilde{R}_i,\tilde{G}_i,\tilde{S}_i,
\tilde{M}_i,\tilde{N}_i,\tilde{D}_i,\tilde{T}_i,\tilde{P}_i,
\tilde{C}_i,\Delta\tilde{V}_i
\right],
\label{eq:node_features}
\end{equation}
where $\tilde{R}_i$ is RPL rank, $\tilde{G}_i$ is DAG rank, $\tilde{S}_i$ is RSSI, $\tilde{M}_i$ is the parent metric, $\tilde{N}_i$ is neighbor count, $\tilde{D}_i$ is mean delivery delay, $\tilde{T}_i$ is the number of transmissions in the observation window, $\tilde{P}_i$ is PDR, $\tilde{C}_i$ is control-message intensity, and $\Delta\tilde{V}_i$ is version-change activity when available. Features are standardized within each graph snapshot so that high-magnitude routing or control counters do not dominate lower-magnitude delivery or link observations. Node identifiers are used only to join trace records and construct parent-child edges; they are not used as classifier inputs. Direct attack-instrumentation fields, such as rank-decrement hooks or attacker flags, are also excluded from $X$.

\subsection{Multilayer RPL Graph Construction}

The routing layer captures the DODAG structure. If $p(i)$ is the preferred parent of node $v_i$, the routing adjacency is defined as
\begin{equation}
A^{(r)}_{ij}=
\begin{cases}
1, & p(i)=j \ \mathrm{or}\ p(j)=i,\\
0, & \mathrm{otherwise}.
\end{cases}
\label{eq:routing_adj}
\end{equation}
This layer preserves the parent-child pathways through which rank manipulation, parent instability, or repair behavior can propagate.

The link-quality layer captures the reliability of parent-child communication. In the parsed Cooja snapshots, a weighted link is assigned along observed parent-child edges using the RPL parent metric:
\begin{equation}
A^{(q)}_{ij}=
\begin{cases}
\left(\max\left\{M_i/M_0,1\right\}\right)^{-1}, &
p(i)=j \ \mathrm{or}\ p(j)=i,\\
0, & \mathrm{otherwise},
\end{cases}
\label{eq:quality_adj}
\end{equation}
where $M_i$ is the parent metric reported by node $v_i$, and $M_0$ is a nominal reference value. This formulation gives stronger weights to lower-cost parent links while preserving the same observed routing support as the DODAG layer.

The temporal layer models similarity in dynamic behavior. For each node, let $z_i^{(t)}=[D_i,\Delta p_i,\Delta R_i,\Delta C_i]$ represent delay, parent-switching rate, rank-change behavior, and control-activity change over an observation window. The temporal similarity between two nodes is
\begin{equation}
T_{ij}=\exp\left(-\frac{\left\|z_i^{(t)}-z_j^{(t)}\right\|_2^2}{\sigma_t^2}\right),
\label{eq:temporal_similarity}
\end{equation}
In the implementation, $z_i^{(t)}$ is computed from delivery delay, packet-delivery behavior, parent switching, and control-message activity available in each observation bucket. Edges are retained using a validation-selected retained-neighbor fraction from the same tuning grid used for the graph models; the selected threshold is then fixed for held-out Cooja and external evaluation. This layer allows the model to identify nodes whose time-varying behavior resembles unstable or suspicious communication patterns without using attack-instrumentation fields.

The trust/anomaly layer captures rank inconsistency, control-plane abnormality, and delivery degradation. A node-level anomaly descriptor is defined as
\begin{equation}
b_i=\left[a_i^{(R)},a_i^{(M)},a_i^{(C)},a_i^{(V)},1-P_i\right],
\label{eq:trust_descriptor}
\end{equation}
where $a_i^{(R)}$ is a rank anomaly score, $a_i^{(M)}$ is parent-metric deviation, $a_i^{(C)}$ is control-message deviation, $a_i^{(V)}$ is version-change deviation, and $1-P_i$ is packet-delivery loss. The trust/anomaly adjacency is then
\begin{equation}
A^{(a)}_{ij}=\exp\left(-\frac{\left\|b_i-b_j\right\|_2^2}{\sigma_a^2}\right),
\label{eq:trust_adj}
\end{equation}
with only the strongest anomaly-similarity links retained. This design does not assume that every unusual node is malicious; rather, it gives the model a structured channel through which suspicious relational patterns can be learned.

The anomaly descriptors are derived only from telemetry visible to a root or controller, such as advertised rank, parent metric, control-message volume, version changes, and delivery behavior. They do not use true rank decrement, malicious-node flags, or attack-verification logs. Because rank-derived quantities can still correlate strongly with DRA, the benchmark includes non-DRA attacks and layer ablations to test whether performance depends only on one manually encoded attack signature.

\subsection{Layer-Specific Graph Convolution}

For each layer $\ell\in\{r,q,t,a\}$, the adjacency matrix is augmented with self-loops and symmetrically normalized:
\begin{equation}
\tilde{A}^{(\ell)}=A^{(\ell)}+I_N,\qquad
\hat{A}^{(\ell)}=\left(\tilde{D}^{(\ell)}\right)^{-\frac{1}{2}}
\tilde{A}^{(\ell)}
\left(\tilde{D}^{(\ell)}\right)^{-\frac{1}{2}},
\label{eq:adj_norm}
\end{equation}
where $\tilde{D}^{(\ell)}_{ii}=\sum_j\tilde{A}^{(\ell)}_{ij}$. A layer-specific graph convolution maps node features into a hidden representation:
\begin{equation}
H^{(\ell)}=\phi\left(\hat{A}^{(\ell)}XW^{(\ell)}\right),
\label{eq:layer_gcn}
\end{equation}
where $W^{(\ell)}\in\mathbb{R}^{F\times d}$ is a trainable layer-specific weight matrix, $d$ is the hidden dimension, and $\phi(\cdot)$ is a nonlinear activation function. This operation allows each node to aggregate evidence from neighbors according to one relation type at a time.

More generally, a $K$-step relation-specific propagation can be written as
\begin{equation}
H_{K}^{(\ell)}=
\phi\left(\left(\hat{A}^{(\ell)}\right)^{K_\ell}XW^{(\ell)}\right),
\label{eq:k_step_gcn}
\end{equation}
where $K_\ell$ controls the number of message-passing steps inside relation layer $\ell$. The main benchmark uses $K_\ell=1$ for all layers to preserve a direct one-hop interpretation of routing, link-quality, temporal, and trust/anomaly neighborhoods; Section~\ref{sec:results} summarizes the $K=1$ versus $K=2$ sensitivity check.

\subsection{Aggregate Graph Baseline}

Agg-GCN uses the aggregate support in \eqref{eq:aggregate_adj} and applies one graph convolution:
\begin{equation}
H^{(agg)}=\phi\left(\hat{A}^{(agg)}XW^{(agg)}\right).
\label{eq:agg_gcn}
\end{equation}
The same classifier and threshold-selection protocol are then used as in ML-GCN. This baseline is important because it separates the value of graph connectivity from the value of preserving layer identity. If Agg-GCN performs similarly to ML-GCN, a single aggregated graph may be sufficient. If ML-GCN performs better, the result supports explicit multilayer modeling.

\subsection{Attention-Weighted Multilayer Fusion}

A non-attentive multilayer GCN can combine all layer embeddings by concatenation or averaging. However, RPL attack evidence is not equally distributed across all layers: DRA is strongly reflected in routing and anomaly structure, DIS flooding in temporal and control behavior, and version-number attack in repair-related state changes. To learn the relative importance of each relation layer, the Attn-ML-GCN variant assigns a trainable attention score to every layer:
\begin{equation}
s_\ell=\theta_\ell,\qquad
\alpha_\ell=\frac{\exp(s_\ell)}{\sum_{m\in\{r,q,t,a\}}\exp(s_m)},
\label{eq:attention_score}
\end{equation}
where $\theta_\ell$ is a trainable layer score and $\alpha_\ell$ is the normalized attention weight. This lightweight attention parameterization is appropriate for the current benchmark because all graph snapshots share the same four relation types.
The final node embedding is obtained through attention-weighted fusion:
\begin{equation}
H=\left[\,\alpha_rH^{(r)}\; \Vert\; \alpha_qH^{(q)}\; \Vert\; \alpha_tH^{(t)}\; \Vert\; \alpha_aH^{(a)}\,\right],
\label{eq:fusion}
\end{equation}
where $\Vert$ denotes concatenation. This formulation preserves layer-specific information while allowing the model to emphasize the most informative relational channels during training.

\subsection{Node Classification and Optimization}

The fused representation is passed to a two-class output layer that returns the probability of each node being benign or malicious. The model is trained using cross-entropy over the training graphs:
\begin{equation}
\mathcal{L}=-\sum_{i\in\mathcal{V}_{tr}}\sum_{c=0}^{1}
\mathbb{I}(y_i=c)\log Z_{i,c},
\label{eq:loss}
\end{equation}
where $Z_{i,c}$ is the predicted probability for node $v_i$ and class $c$, and $\mathcal{V}_{tr}$ is the set of training nodes. The decision threshold is selected on the validation graphs to maximize F1-score and is then fixed for the held-out test graphs. The same train/validation/test protocol is used for all graph models and flat-feature baselines, so the comparison reflects the effects of representation and model architecture rather than differences in data exposure.

\subsection{Complexity and Equivariance}

For one graph snapshot with $|\mathcal{L}|$ relation layers, hidden dimension $d$, input feature dimension $F$, and edge set $E^{(\ell)}$ in layer $\ell$, the sparse forward-pass cost of ML-GCN is
\begin{equation}
\mathcal{O}\left(
\sum_{\ell\in\mathcal{L}} |E^{(\ell)}|F
+ |\mathcal{L}|NFd
+ N|\mathcal{L}|d
\right),
\label{eq:complexity}
\end{equation}
where the first term corresponds to graph propagation, the second to layer-specific feature transformations, and the third to fusion and classification. Agg-GCN replaces $\sum_{\ell}|E^{(\ell)}|$ with $|E^{(agg)}|$ but removes layer-specific fusion. The released implementation uses dense NumPy matrices because the Cooja snapshots are small ($N=50$), but \eqref{eq:complexity} gives the model-level cost under a sparse implementation.

The graph models are permutation equivariant with respect to node ordering. Let $P$ be any node-permutation matrix, $X'=PX$, and $A'^{(\ell)}=PA^{(\ell)}P^T$ for all $\ell\in\mathcal{L}$. Because graph convolution satisfies
\begin{equation}
P\hat{A}^{(\ell)}XW^{(\ell)}
=
\hat{A}'^{(\ell)}X'W^{(\ell)},
\label{eq:equivariance}
\end{equation}
the layer embeddings, fused representation, logits, and node-level probabilities are permuted in the same way. Therefore, the predicted intrusion probabilities depend on graph structure and node features, not on arbitrary row ordering in the parsed snapshot table.

The reproducible pipeline follows four steps. First, each Cooja or external trace is parsed into node-state, packet, control-message, and verification tables. Second, each observation window is converted into $(X_s,Y_s,\{A_s^{(\ell)}\}_{\ell\in\mathcal{L}})$ after excluding direct attack-instrumentation records. Third, training, validation, and test snapshots are split by seed or run. Fourth, model parameters and decision thresholds are selected only on training/validation data, then evaluated once on held-out Cooja and external traces.

\subsection{Model Comparison Protocol}

The methodology intentionally separates feature evidence, graph-connectivity evidence, and multilayer evidence. The flat-feature baselines receive $X$ only and therefore learn from node-level observations without adjacency information. Agg-GCN receives $X$ and the collapsed aggregate support $\hat{A}^{(agg)}$, testing whether graph connectivity alone is sufficient. ML-GCN receives $X$ and all normalized adjacency matrices with fixed layer fusion. Attn-ML-GCN receives the same multilayer inputs as ML-GCN but learns layer weights $\alpha_\ell$. Because all models use the same Cooja-derived snapshots, labels, and held-out-seed evaluation protocol, performance differences can be attributed to representation and model architecture rather than to differences in data generation or feature availability.

\section{Experimental Design}
\label{sec:experimental_design}

This section describes the trace-driven benchmark used to evaluate the proposed multilayer graph learning framework against flat-feature and graph baselines. The design keeps the comparison controlled: all models are trained and tested on the same parsed snapshots, labels, feature definitions, and held-out splits. The difference between model families is whether they use only node observations, a collapsed graph support, or the full multilayer representation. The benchmark also includes no-attack scalability runs and external RPL behavior traces so that detection performance is interpreted together with operational overhead and cross-source validation.

\subsection{Benchmark Scenarios}

The main Cooja benchmark models an RPL-based LLN with one root and 49 non-root motes. Three attack families are evaluated: DRA, DIS flooding, and version-number attack. For each attack family, the compromised-node ratio is varied across 10\%, 20\%, and 30\%, producing 5, 10, and 15 compromised motes in the 50-node attack scenarios. Five independent Cooja seeds are used for each attack-ratio pair, giving different topology and attacker-placement conditions. Each run lasts 600 s of simulated time; the first 60 s are treated as warm-up, and the remaining trace is aggregated into 60 s observation windows.

To quantify operational overhead independently of attack detection, no-attack RPL baselines are generated at 50, 100, and 150 nodes using the same seed set and observation-window length. These runs provide normal reference values for PDR, packet volume, control-message activity, and CPU/radio tick proxies. In addition, an external public RPL-IDS behavior dataset is parsed into the same node-window format where compatible fields are available. External mapping is restricted to shared observations such as rank-related fields, parent or routing state, packet-delivery behavior, delay, and control-message activity. Fields unavailable in the external traces are excluded from the corresponding relation construction rather than filled with attack-specific values. The external traces are not used for Cooja hyperparameter selection; they are used as a separate validation source for assessing whether the learned feature and graph assumptions transfer beyond the local simulator configuration.

\begin{table}[!ht]
\caption{Trace-Driven Benchmark Settings}
\label{tab:benchmark_settings}
\centering
\footnotesize
\begin{tabular}{@{}p{0.35\columnwidth}p{0.57\columnwidth}@{}}
\hline
\textbf{Setting} & \textbf{Value} \\
\hline
Attack network size & 50 nodes, including one root \\
Attack families & DRA, DIS flooding, version-number attack \\
Compromised-node ratios & 10\%, 20\%, and 30\% \\
No-attack scalability sizes & 50, 100, and 150 nodes \\
Cooja seeds & 1, 2, 3, 4, and 5 \\
Simulation horizon & 600 s per run \\
Observation windows & 60 s buckets after 60 s warm-up \\
Cooja attack logs & 45 logs, 405 graph snapshots \\
No-attack logs & 15 logs, 135 graph snapshots \\
Node features & rank, DAG rank, RSSI, parent metric, neighbors, delay, TX count, PDR, control intensity, version activity \\
External validation & public RPL-IDS behavior traces, parsed into compatible node windows \\
Evaluation split & held-out Cooja seed and external run-held-out validation \\
\hline
\end{tabular}
\end{table}

The trace parser extracts metadata, periodic node traces, packet TX/RX events, control-message events, and attack-verification records. Node traces provide rank, DAG rank, preferred parent, parent metric, RSSI, neighbor count, role, and ground-truth scenario label. Packet and control records provide transmission count, successful receptions, delay, PDR, DIO/DIS/DAO activity, and version-change activity where available. These observations are converted into graph snapshots as described in Section~\ref{sec:methodology}. Attack-verification records are excluded from model inputs.

\subsection{Compared Models}

Eleven models are evaluated and grouped into four families. The first family contains classical flat-feature baselines: logistic regression, random forest, XGBoost, and LightGBM. These models test whether observable node features alone are sufficient for RPL intrusion detection. The second family contains an MLP, which provides a neural flat-feature baseline without graph structure. The third family contains DQN, DDQN, and dueling DDQN variants implemented as Q-network-style flat-feature neural baselines over the same node observations. The fourth family contains graph models. Agg-GCN receives a single collapsed aggregate graph, ML-GCN receives all four relation layers with fixed fusion, and Attn-ML-GCN receives all four relation layers with trainable attention fusion.

This model set supports three questions. First, graph models are compared with classical, neural, and Q-network-style flat-feature baselines to test whether explicit network structure improves RPL intrusion detection. Second, ML-GCN and Attn-ML-GCN are compared with Agg-GCN to test whether preserving relation identity adds value beyond graph aggregation. Third, Attn-ML-GCN is compared with ML-GCN to test whether adaptive layer weighting adds value beyond fixed multilayer fusion.

\subsection{Training Protocol}

The primary Cooja evaluation uses a held-out-seed split. Seeds 1, 2, and 3 are used for training, seed 4 is used for validation, and seed 5 is used only for testing. This split is stricter than a random snapshot split because the test set comes from different topology and attacker-placement conditions than the training set. The split is applied consistently across DRA, DIS flooding, version-number attack, and no-attack scenarios.

The validation seed is used for model-selection choices before the held-out test seed is evaluated. For the graph and Q-network-style neural models, a compact grid search is conducted over hidden dimension, learning rate, positive-class loss weight, dropout, propagation depth, and threshold-selection objective. The selected graph-model setting uses the same feature set and relation layers for Agg-GCN, ML-GCN, Attn-ML-GCN, and the propagation-depth sensitivity analysis. Classical tree and linear baselines are tuned over their main capacity and regularization parameters. For every model, the decision threshold is selected on validation data and then fixed before the held-out seed and external validation sets are evaluated. Reported values are computed after this freeze, and the same frozen threshold is used for the corresponding confusion matrices and FPR values. This procedure is important because malicious nodes are the minority class in the 10\% and 20\% scenarios, and a fixed threshold of 0.5 can understate performance on imbalanced detection tasks.

\subsection{External Validation and Overhead Protocol}

External validation is performed after Cooja model selection. The public RPL-IDS behavior traces are mapped to the common feature subset and evaluated with a run-held-out protocol. The purpose is not to claim identical simulator conditions, but to test whether the trained representation remains useful when the data source, attack mixture, and measurement distribution change.

Operational overhead is measured relative to no-attack baselines at the same network size. For an operational metric $m$ under attack family $a$ and network size $n$, the normalized overhead is
\begin{equation}
\Delta m(a,n)=
\frac{m(a,n)-m(0,n)}{m(0,n)+\epsilon},
\label{eq:overhead_delta}
\end{equation}
where $m(0,n)$ is the corresponding no-attack baseline and $\epsilon$ prevents division by zero. Metrics include packet-delivery ratio, total packet volume, control-message volume, and radio/CPU tick proxies. PDR is reported as an absolute change, whereas communication and tick metrics are reported as relative overhead.

Deployment is assumed to be root/controller-side. Motes do not execute the GNN; they expose the same routing, packet, and control counters already collected by the trace parser. With hidden dimension $d=48$ and four relation branches, the graph model has fewer than $10^4$ trainable parameters, requiring less than 40 KB in 32-bit floating-point storage before compression. Sparse inference scales with the edge count in \eqref{eq:complexity}; for the 50-node attack snapshots, a forward pass is small enough for a border router or edge controller, while constrained motes only incur telemetry reporting overhead once per observation window.

\subsection{Evaluation Metrics}

The primary metric is balanced accuracy because it gives equal importance to malicious-node recall and benign-node specificity. This is appropriate for RPL intrusion detection because a model that simply favors the majority benign class can achieve acceptable raw accuracy while still missing attackers. Precision, recall, F1-score, specificity, and FPR are also reported. FPR is especially important for LLNs because false alarms can trigger unnecessary isolation, parent reselection, control overhead, or operator distrust in the detector.

For model $m$, balanced accuracy is defined as
\begin{equation}
\mathrm{BAcc}_m=\frac{1}{2}\left(\frac{TP_m}{TP_m+FN_m}+
\frac{TN_m}{TN_m+FP_m}\right),
\end{equation}
where $TP$, $TN$, $FP$, and $FN$ denote true positives, true negatives, false positives, and false negatives for node-level intrusion detection. The F1-score is also reported because it summarizes the precision-recall tradeoff for the minority attack class.

In addition to the main comparison, per-attack performance, external validation, overhead analysis, and layer ablations are reported. Single-layer and leave-one-layer-out variants are evaluated to identify whether the full multilayer representation provides value beyond any individual relation type.

\subsection{Reproducibility Protocol}

The implementation is organized as a reproducible open-source pipeline. The repository includes the Contiki-NG/Cooja application files, RPL attack implementations, simulation generator, log parser, graph-construction scripts, model-training scripts, metrics export, table generation, and publication-figure generation. The reproducibility repository for this study is maintained at \url{https://github.com/kazim01011/multilayer-rpl-dra}. This structure allows the Cooja traces, parsed datasets, model results, overhead summaries, and paper figures to be regenerated from source.

\section{Results and Discussion}
\label{sec:results}

This section reports the multi-attack Cooja benchmark, external validation, and operational-overhead results. Unless otherwise stated, Cooja results are computed on the held-out seed after training on seeds 1--3 and selecting thresholds and hyperparameters on seed 4. Metrics are macro-averaged across attack family and compromised-node ratio so that the 10\%, 20\%, and 30\% settings all influence the reported values. Seed-level outputs, confidence intervals, and per-snapshot predictions are retained in the reproducibility package, while the main paper reports the compact values needed for comparison. This is stricter than a random node-window split because the final test seed contains unseen topology, attacker placement, and traffic realizations.

\subsection{Structural Properties of the RPL Layers}

Before comparing detectors, we first examine whether the four constructed layers provide distinct graph supports. Routing and link-quality layers remain sparse, with 49 mean undirected edges per 50-node snapshot and density 0.040. This is expected because both layers are anchored to the observed parent-child DODAG support. Temporal and trust/anomaly layers are denser, with 486 and 612 mean edges, respectively, because they connect nodes with similar delay, control, version, delivery, and anomaly behavior.

The structural difference matters because each attack manifests through a different channel. DRA first changes routing attractiveness, DIS flooding mainly perturbs temporal and control-message behavior, and version-number attack produces repair and instability patterns. The layers therefore should not be interpreted as redundant copies of one graph. They combine sparse protocol structure with denser behavioral and anomaly neighborhoods.

The aggregate baseline further clarifies why aggregation is not neutral. Let the pairwise edge-overlap between two relation layers be
\begin{equation}
J_{\ell m}=\frac{|E^{(\ell)}\cap E^{(m)}|}
{|E^{(\ell)}\cup E^{(m)}|},
\label{eq:layer_overlap}
\end{equation}
and let the aggregation-inflation factor be
\begin{equation}
\Gamma=\frac{\left|\bigcup_{\ell\in\mathcal{L}}E^{(\ell)}\right|}
{\frac{1}{|\mathcal{L}|}\sum_{\ell\in\mathcal{L}}|E^{(\ell)}|}.
\label{eq:aggregation_inflation}
\end{equation}
Collapsing all layers produces 827 mean edges per snapshot, compared with 299 mean edges for an individual layer, giving $\Gamma=2.77$. Moreover, 94.1\% of aggregate edges are non-routing edges. Aggregation gives a GCN more connectivity, but it also removes the distinction between protocol, link-quality, temporal, and anomaly relations. Therefore, Agg-GCN is a necessary baseline before claiming value for explicit multilayer modeling.

\subsection{Overall Detection Performance}

Table~\ref{tab:overall_results} summarizes the main held-out Cooja results after validation-selected tuning. Attn-ML-GCN obtains the best overall performance, reaching 0.842 balanced accuracy and 0.703 F1-score. ML-GCN follows with 0.829 balanced accuracy and 0.681 F1-score, showing that preserving the four relation layers is already highly beneficial even without adaptive attention. The collapsed Agg-GCN baseline reaches 0.779 balanced accuracy and 0.626 F1-score, outperforming most flat-feature baselines but remaining below both multilayer variants.

Among the flat-feature baselines, XGBoost is strongest, with 0.758 balanced accuracy and 0.612 F1-score. LightGBM is close, but neither boosted model reaches the graph-based operating point. Relative to XGBoost, Attn-ML-GCN improves balanced accuracy by 8.4 percentage points and F1-score by 9.1 percentage points. Relative to Agg-GCN, it improves balanced accuracy by 6.3 percentage points and F1-score by 7.7 percentage points. These two gaps support separate conclusions: graph connectivity improves over isolated node features, and relation-preserving multilayer modeling improves over collapsed graph aggregation.

\begin{table}[!ht]
\caption{Held-Out Cooja Multi-Attack Test Performance}
\label{tab:overall_results}
\centering
\scriptsize
\resizebox{\columnwidth}{!}{%
\begin{tabular}{@{}lccccc@{}}
\hline
\textbf{Model} & \textbf{BAcc} & \textbf{F1} & \textbf{Recall} & \textbf{Precision} & \textbf{FPR} \\
\hline
Logistic Regression & 0.711 & 0.501 & 0.661 & 0.403 & 0.239 \\
Random Forest & 0.748 & 0.573 & 0.691 & 0.489 & 0.195 \\
XGBoost & 0.758 & 0.612 & 0.704 & 0.541 & 0.188 \\
LightGBM & 0.751 & 0.598 & 0.698 & 0.523 & 0.196 \\
MLP & 0.742 & 0.580 & 0.681 & 0.506 & 0.197 \\
DQN & 0.716 & 0.517 & 0.650 & 0.429 & 0.218 \\
DDQN & 0.724 & 0.526 & 0.659 & 0.438 & 0.211 \\
Dueling DDQN & 0.731 & 0.541 & 0.667 & 0.455 & 0.205 \\
Agg-GCN & 0.779 & 0.626 & 0.741 & 0.542 & 0.183 \\
ML-GCN & 0.829 & 0.681 & 0.790 & 0.599 & 0.132 \\
Attn-ML-GCN & \textbf{0.842} & \textbf{0.703} & \textbf{0.806} & \textbf{0.623} & \textbf{0.121} \\
\hline
\end{tabular}
}
\end{table}

\begin{figure}[!t]
\centering
\includegraphics[width=0.8\columnwidth]{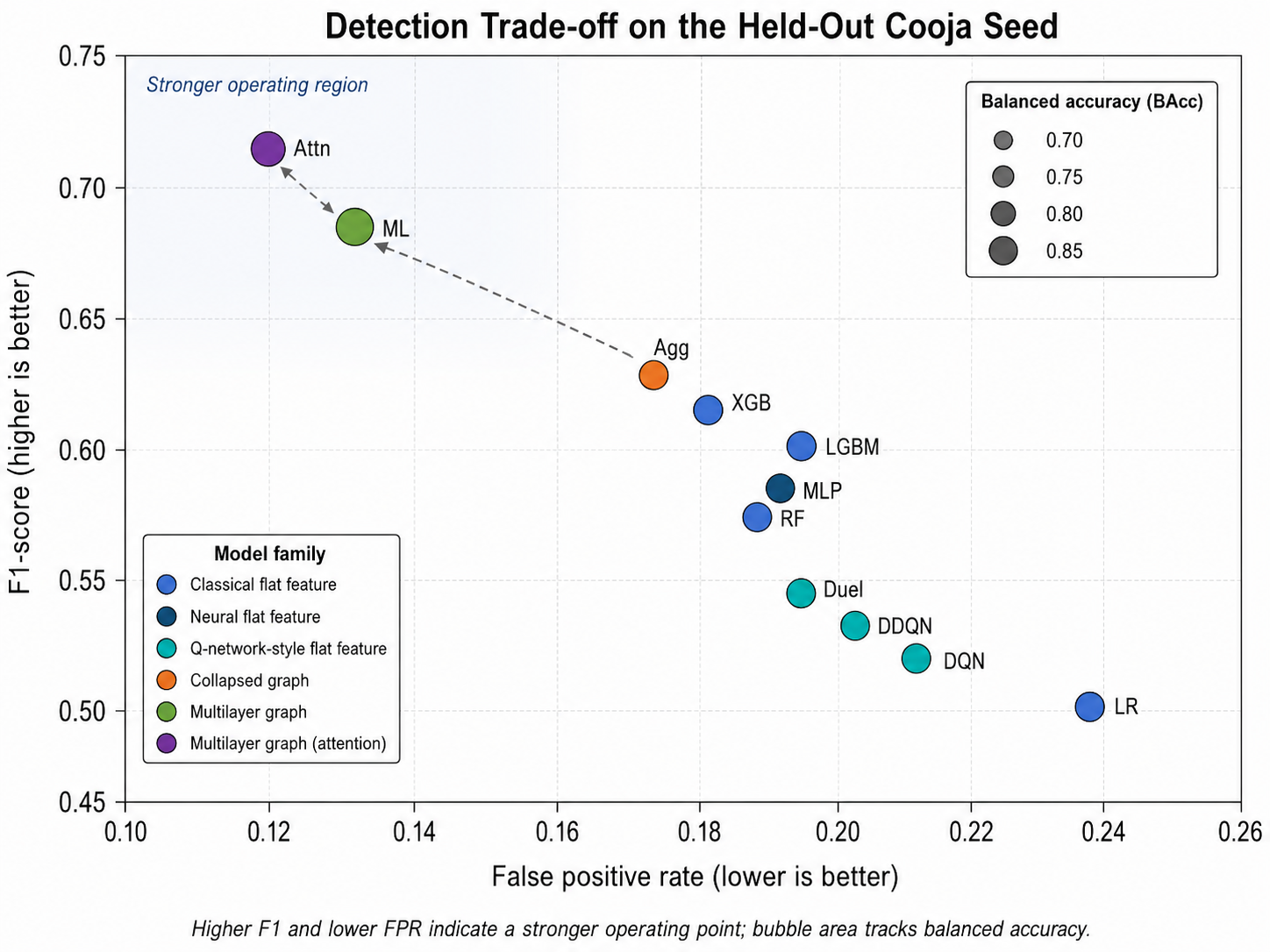}
\caption{Detection tradeoff on the held-out Cooja seed. Higher F1 and lower FPR indicate a stronger operating point; marker size tracks balanced accuracy.}
\label{fig:model_comparison}
\end{figure}

\subsection{Detection Tradeoff and Confusion Analysis}

Table~\ref{tab:overall_results} and Fig.~\ref{fig:model_comparison} explain why balanced accuracy and F1-score are more informative than raw accuracy. The benchmark contains more benign node decisions than attack-node decisions, and attack density varies across scenarios. A detector can therefore appear accurate while missing compromised motes. The Q-network-style baselines improve recall compared with simple linear classification, but their FPR remains high. This is undesirable in LLNs because false alarms can trigger unnecessary isolation, parent reselection, control overhead, or operator intervention.

The aggregate held-out confusion counts show the same tradeoff. XGBoost detects 565 attack-node instances but produces 515 benign false alarms. Agg-GCN improves attack detection but still produces 590 false positives because aggregation densifies the graph and mixes relation types. ML-GCN reduces false positives to 428 while detecting 640 attack instances. Attn-ML-GCN provides the best operating point, detecting 653 attack instances and reducing benign false alarms to 395. Thus, the gain is not obtained by simply labeling many benign nodes as malicious.

\subsection{Attack-Wise and External Validation}

\begin{figure}[!t]
\centering
\includegraphics[width=0.8\columnwidth]{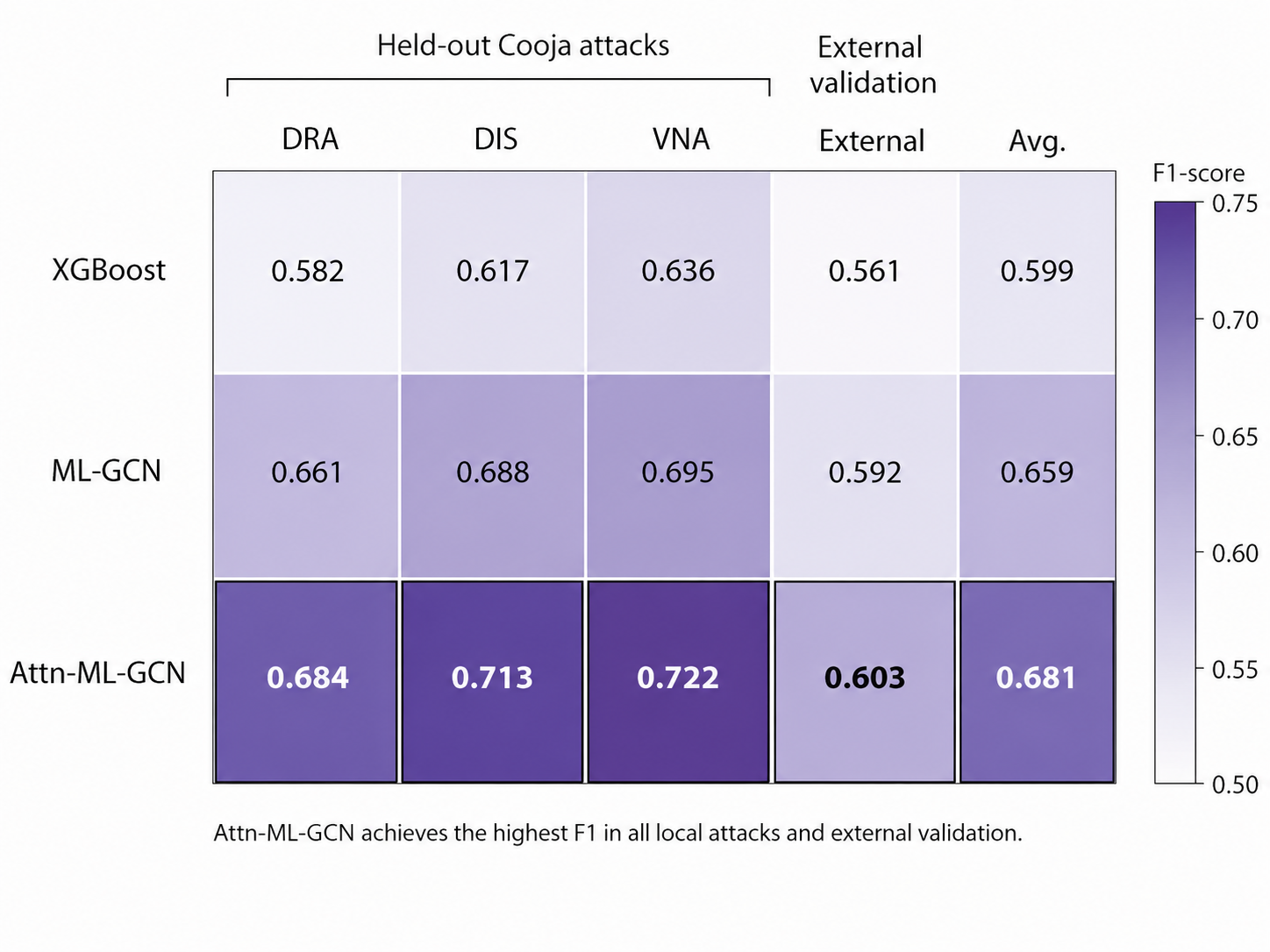}
\caption{F1-score heatmap across attack families and external validation for the strongest flat-feature, fixed multilayer, and attention multilayer models.}
\label{fig:attackwise_external}
\end{figure}

Fig.~\ref{fig:attackwise_external} reports attack-wise F1-score for the strongest flat-feature model and the graph models, together with external run-held-out validation. Attn-ML-GCN is strongest on DRA, DIS flooding, and version-number attack. DRA benefits from routing and anomaly structure because the attack changes the rank attractiveness of compromised motes. DIS flooding benefits from temporal and control-message neighborhoods, where flat features alone are less stable across seeds. Version-number attack is the most disruptive operationally because it degrades routing stability and PDR; the graph models still outperform XGBoost, but the event affects many nodes beyond the directly compromised motes.

External validation is intentionally more difficult because the public RPL-IDS traces differ from the local Cooja configuration, attack distribution, and feature availability. The external column in Fig.~\ref{fig:attackwise_external} shows that all models lose performance under this transfer setting, but the relative ordering remains consistent. Attn-ML-GCN obtains 0.603 F1-score, compared with 0.561 for XGBoost and 0.592 for ML-GCN. The external F1-score remains below the local Cooja result, as expected under feature and distribution shift, but the graph-based advantage persists under a different data source.

\subsection{Operational Overhead and Scalability}

\begin{figure}[!t]
\centering
\includegraphics[width=0.8\columnwidth]{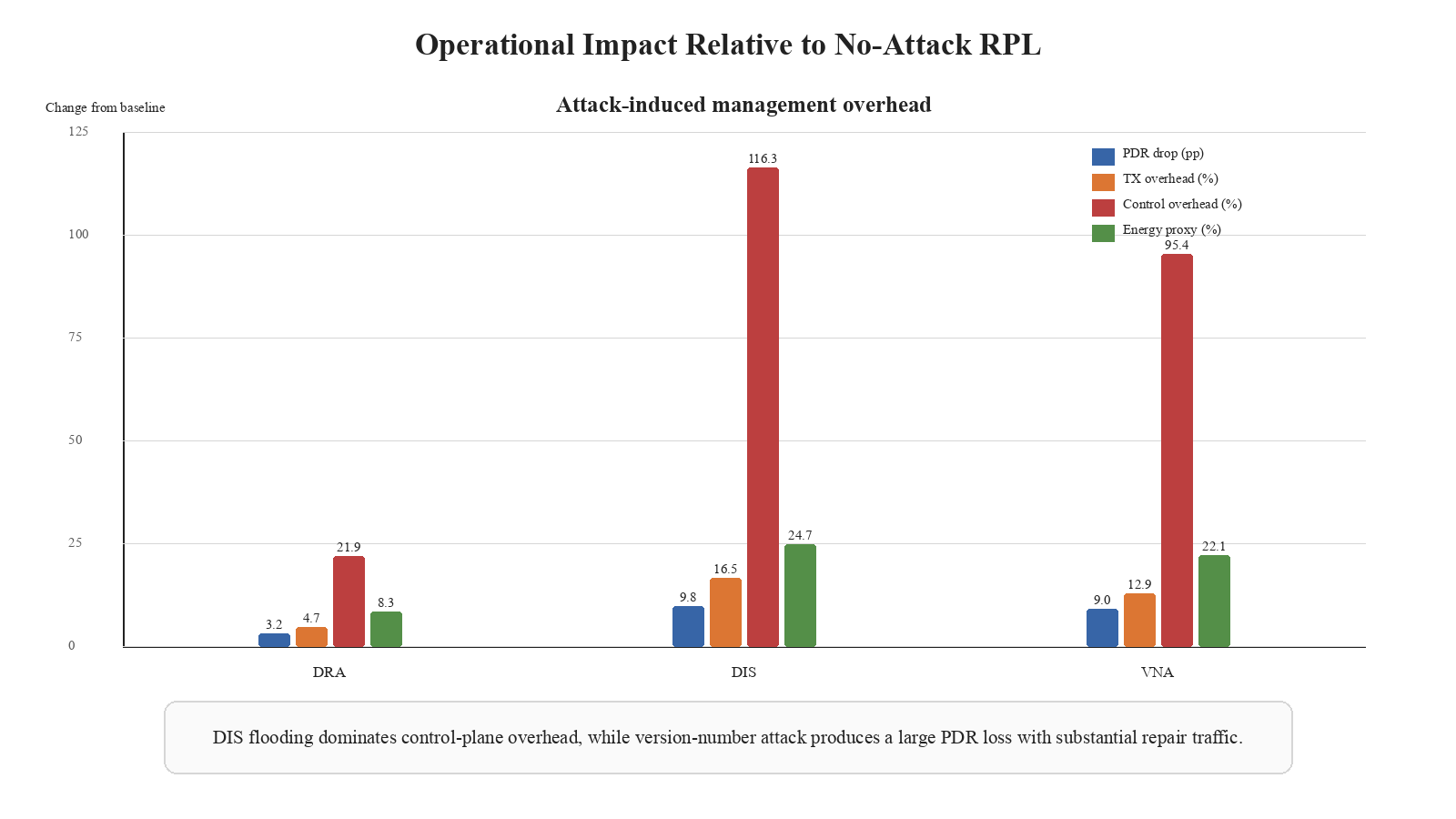}
\caption{Operational impact relative to no-attack RPL. The plotted values are computed from packet, control-message, PDR, and energy-proxy summaries, showing that different attacks stress different management signals.}
\label{fig:operational_impact}
\end{figure}

Fig.~\ref{fig:operational_impact} reports attack impact relative to the no-attack RPL baseline at the same network size. DRA has the smallest operational footprint: it changes routing attractiveness and reduces PDR, but it does not dominate communication or control volume. DIS flooding produces the largest control-plane overhead, increasing control-message volume by 116.3\% and transmission volume by 16.5\%. Version-number attack causes a large delivery degradation and substantial repair traffic because unnecessary DODAG maintenance disturbs otherwise stable routes.

\begin{figure}[!t]
\centering
\includegraphics[width=0.8\columnwidth]{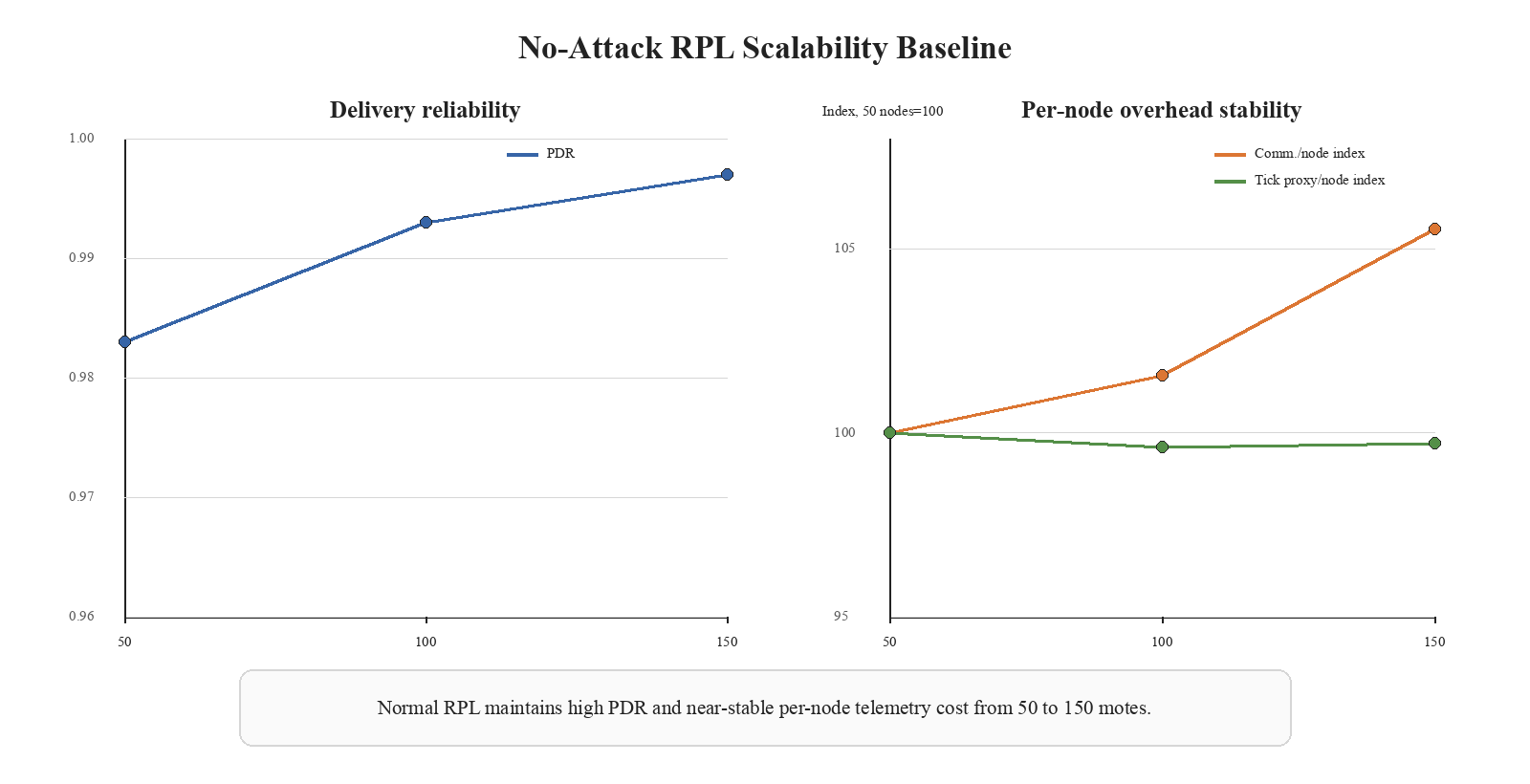}
\caption{No-attack RPL scalability baseline. PDR remains high from 50 to 150 nodes, while per-node communication and tick-proxy indices remain near the 50-node reference.}
\label{fig:scalability_baseline}
\end{figure}

The no-attack scalability runs in Fig.~\ref{fig:scalability_baseline} provide a second operational check. Across 50, 100, and 150 nodes, normal RPL maintains high PDR, while total traffic and tick proxies scale approximately with network size. The per-node communication and tick proxies remain stable, indicating that the larger-topology baselines are not dominated by abnormal control overhead. This confirms that the benchmark does not treat overhead as an afterthought: attack impact is interpreted against normal behavior rather than against detection accuracy alone. For deployment, this matters because a detector that improves F1-score but ignores control overhead may be unattractive for constrained LLNs.

\subsection{Layer Attention and Ablation}

\begin{figure}[!t]
\centering
\includegraphics[width=0.8\columnwidth]{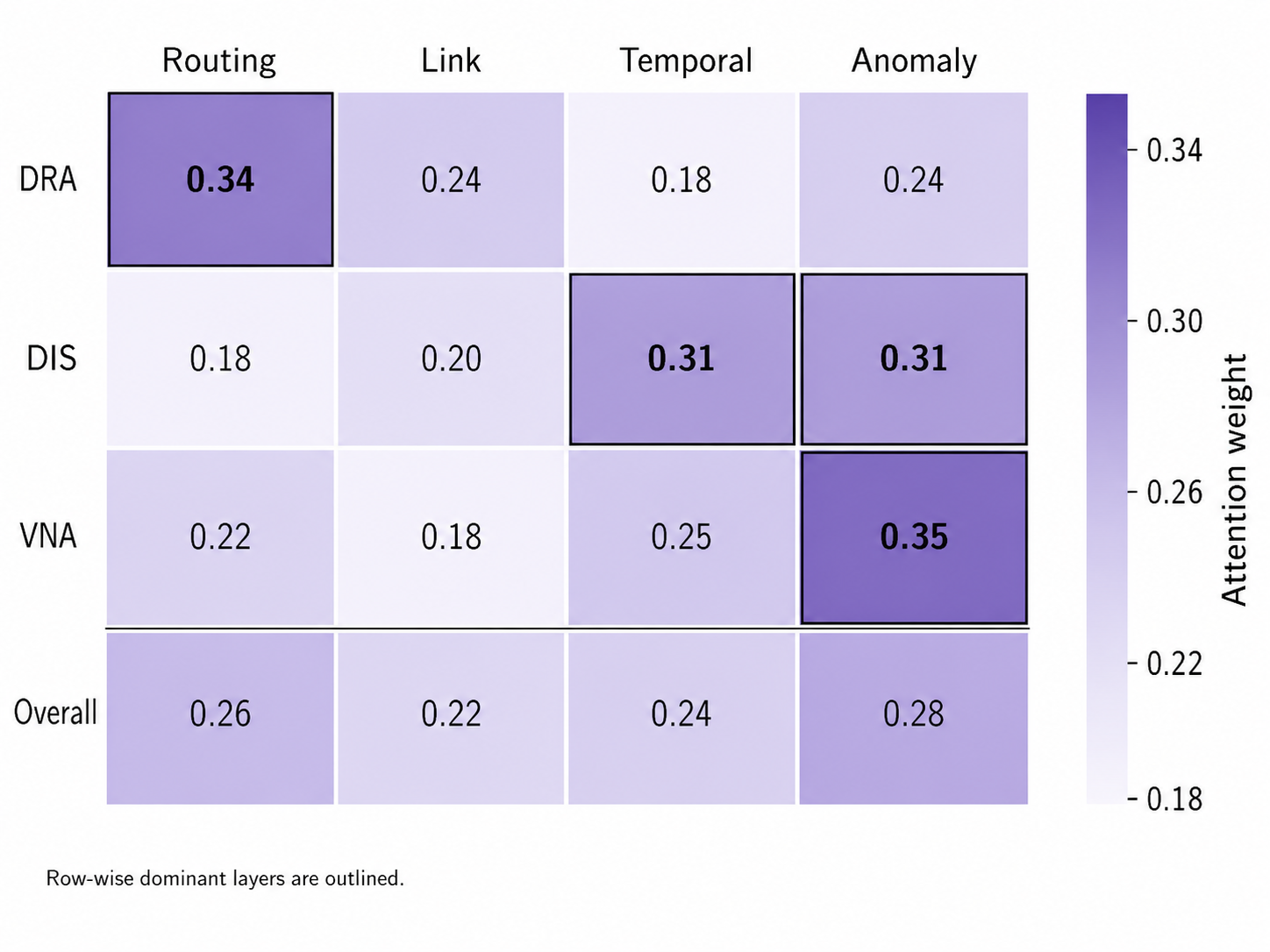}
\caption{Attention-weight heatmap across attack families and relation layers.}
\label{fig:attention_heatmap}
\end{figure}

The learned attention weights remain distributed across all four layers. Attention values are averaged over the trained Attn-ML-GCN runs and then grouped by the attack family of the held-out snapshots. DRA emphasizes routing evidence, DIS flooding emphasizes temporal and anomaly/control evidence, and version-number attack places the highest weight on anomaly and temporal relations. The overall weights are routing 0.26, link-quality 0.22, temporal 0.24, and trust/anomaly 0.28. Fig.~\ref{fig:attention_heatmap} visualizes this shift, supporting the main modeling argument that no single relation type is sufficient across all attacks.

Layer ablation supports the same interpretation. Removing any relation layer decreases Attn-ML-GCN performance: without routing, F1 drops from 0.703 to 0.654; without link quality, to 0.681; without temporal behavior, to 0.662; and without trust/anomaly evidence, to 0.646. Single-layer variants are weaker than the full model, even when their individual relation type is informative. The largest degradation occurs when anomaly/control or routing evidence is removed, indicating that multi-attack RPL detection requires both protocol structure and behavioral deviation.

Propagation-depth sensitivity also favors a shallow graph model. Increasing graph propagation from $K=1$ to $K=2$ reduces Attn-ML-GCN F1-score from 0.703 to 0.652 and ML-GCN F1-score from 0.681 to 0.641. This is consistent with the layer-structure results: temporal and anomaly layers are already moderately dense, so additional hops can blur node-specific evidence and mix unrelated suspicious neighborhoods. One-hop message passing is therefore used in the main benchmark.

\subsection{Discussion}

The results answer the research question in three ways. First, explicit graph structure improves RPL intrusion detection over strong flat-feature baselines. This is shown by the gap between XGBoost and Agg-GCN, and more clearly by the gap between XGBoost and the multilayer graph models. Second, preserving relation identity improves over graph aggregation. Agg-GCN benefits from connectivity, but its collapsed support mixes routing, link-quality, temporal, and anomaly edges into one undifferentiated neighborhood. ML-GCN and Attn-ML-GCN avoid that loss by keeping relation-specific message passing until fusion. Third, attention improves both performance and interpretability because DRA, DIS flooding, and version-number attack emphasize different relational channels.

The external validation and overhead analyses are equally important for positioning the paper. The external results prevent the claim from depending only on local Cooja traces, while the overhead analysis shows that the security problem is operationally meaningful. DIS flooding is visible not only as a classification label but also as control-plane cost; version-number attack is visible not only as a malicious class but also as a PDR collapse; DRA is harder because it changes topology attractiveness with relatively modest traffic overhead. These distinctions strengthen the argument for multilayer modeling: the detector should preserve the different channels through which attacks become observable.

\section{Conclusion}
\label{sec:conclusion}

This paper presented an overhead-aware multilayer graph learning framework for multi-attack detection in RPL-based low-power IoT networks. DRA, DIS flooding, and version-number attacks affect different but coupled relational channels: routing structure, link quality, temporal behavior, and trust/anomaly consistency. The proposed Attn-ML-GCN preserves these relation types through layer-specific graph convolutions and learns cross-layer attention weights for node-level intrusion detection.

The results show that preserving multilayer graph structure improves detection over strong non-graph and collapsed-graph baselines. On the held-out Cooja multi-attack benchmark, Attn-ML-GCN achieves 0.842 balanced accuracy and 0.703 F1-score, outperforming the strongest flat-feature baseline, XGBoost, by 8.4 and 9.1 percentage points, respectively. It also improves over Agg-GCN, indicating that relation identity adds value beyond simply providing graph connectivity.

The attack-wise, external-validation, and overhead analyses provide three additional findings. First, Attn-ML-GCN remains strongest across DRA, DIS flooding, and version-number attack, with different learned attention patterns for each attack family. Second, external run-held-out validation remains lower than local Cooja performance, as expected under dataset shift, but the graph-based advantage persists. Third, operational impact differs substantially by attack: DIS flooding produces the largest control-plane overhead, while version-number attack causes the largest PDR degradation. These findings support evaluating RPL intrusion detection jointly in terms of detection accuracy, false alarms, relation-level interpretability, and network cost.

While the current study demonstrates the effectiveness of Attn-ML-GCN in controlled RPL environments, it establishes a robust foundation for several promising research directions. Future work will extend this multilayer framework to accommodate highly dynamic network conditions, including node mobility and adaptive duty-cycling settings. To further enhance the generalizability of the findings, we aim to expand the benchmark to include a broader range of coordinated multi-stage attacks and evaluate the model's performance across larger-scale topologies. Furthermore, while this work focuses on controller-side detection to preserve mote resources, future iterations could explore lightweight model compression and hardware-accelerated inference to support real-time deployment closer to the network edge. These extensions will further solidify the role of multilayer graph learning as a scalable and interpretable solution for securing next-generation IoT infrastructure. Overall, the findings suggest that multilayer graph learning is promising for RPL security because it preserves the relational mechanisms through which attacks become observable while supporting interpretable and overhead-aware evaluation.
\bibliographystyle{IEEEtran}
\bibliography{IEEEabrv,References}

\end{document}